\documentclass[journal]{IEEEtran}
\usepackage{amsmath,amssymb,bm,amsthm,booktabs,array}
\usepackage{graphicx}
\usepackage{algorithm}
\usepackage{algpseudocode}
\usepackage{cite}
\usepackage{microtype}
\usepackage[colorlinks,citecolor=blue,linkcolor=blue,urlcolor=blue]{hyperref}
\newtheorem{assumption}{Assumption}
\newtheorem{lemma}{Lemma}
\newtheorem{proposition}{Proposition}
\newtheorem{theorem}{Theorem}
\newtheorem{corollary}{Corollary}
\newcommand{\Prob}{\mathbb P}
\newcommand{\cS}{\mathcal S}
\newcommand{\cJ}{\mathcal J}
\begin{document}
\title{Selective Wireless Edge for Embodied Intelligence}
\author{Tuo~Wu, Kangda~Zhi, Jie~Tang, Maged~Elkashlan, M\'{e}rouane~Debbah,~\IEEEmembership{Fellow,~IEEE}, and Matthew~C.~Valenti,~\IEEEmembership{Fellow,~IEEE}%
\thanks{Corresponding author: Jie Tang.}%
\thanks{T. Wu and J. Tang are with the School of Electronic and Information Engineering, South China University of Technology, Guangzhou 510640, China (e-mail: wutuo@scut.edu.cn; eejtang@scut.edu.cn).}%
\thanks{K. Zhi is with Harbin Institute of Technology (Shenzhen), Shenzhen 518055, China (e-mail: zhikangda@hit.edu.cn).}%
\thanks{M. Elkashlan is with the School of Electronic Engineering and Computer Science, Queen Mary University of London, London E1 4NS, U.K. (e-mail: maged.elkashlan@qmul.ac.uk).}%
\thanks{M. Debbah is with the KU 6G Research Center, Department of Computer and Information Engineering, Khalifa University, Abu Dhabi 127788, United Arab Emirates, and also with CentraleSup\'{e}lec, Universit\'{e} Paris-Saclay, 91192 Gif-sur-Yvette, France (e-mail: merouane.debbah@ku.ac.ae).}%
\thanks{M. C. Valenti is with the Lane Department of Computer Science and Electrical Engineering, West Virginia University, Morgantown, WV 26506, USA (e-mail: valenti@ieee.org).}}
\maketitle
\begin{abstract}
Wireless edge assistance can support embodied applications if information arrives while physical actions can still be corrected. This paper studies task-risk-aware resource allocation for locally autonomous robots sharing bidirectional wireless links and a reserved edge processor. We use conditional bounds on task-failure probabilities under local execution, successful assistance, and fallback after service failure to formulate a joint task-failure constraint. We then minimize reserved radio energy subject to this constraint. Under a batch delivery protocol, we derive exact fixed-set feasibility and duration-allocation results. Delay-dependent risk induces an effective delivery deadline, while energy bounds limit the gains from allocation and changes to the release protocol. An extension includes computation, sensing and processing, and active circuit costs, for which using all available transmission time need not be optimal. A simulated localization-assisted stopping task demonstrates the value of timely information, but simple selection and properly optimized equal active slots remain close to the exact benchmark. Controlled transport-load and synthetic affine-risk studies identify when resource competition changes this conclusion. The experiments use a fixed controller and finite risk calibration; they do not validate a learned embodied policy or a visual perception pipeline. These results delineate the benefits and current evidence limits of selective assistance.

\end{abstract}
\section{Introduction}\label{sec:intro}
\IEEEPARstart{S}{ixth}-generation (6G) wireless networks are envisioned as infrastructure connecting communication, sensing, computing, and intelligence~\cite{itu,saad,letaief}. Progress in edge intelligence~\cite{edgeintelligence,edgeai}, integrated sensing and communication~\cite{isac}, adaptive connectivity~\cite{selffas}, and localization~\cite{selfris} enables networks to complement onboard capabilities with external computation and observations. Embodied intelligence makes the value of these capabilities concrete: a robot must turn information into physical actions. Developments such as RT-1~\cite{rt1}, RT-2~\cite{rt2}, and Open X-Embodiment~\cite{openx} demonstrate advances in learning robotic policies, but do not imply that every action requires remote inference. A locally autonomous robot may instead request assistance selectively. This raises a resource-allocation question: which robots need external information, and when must it arrive to improve their task outcomes?

Cloud robotics provides architectures for sharing computation and information~\cite{hucloud,kehoe}. Selective offloading accounts for local uncertainty and communication cost~\cite{chinchali}; Where2comm exchanges perceptual information using spatial confidence maps~\cite{where2comm}; and action deviation-aware hybrid inference requests remote verification of selected local actions~\cite{adahi}. Semantic and goal-oriented communication likewise relate information exchange to application objectives~\cite{semantic,beyondbits}, while the tactile Internet emphasizes timely physical interaction~\cite{tactile}. These perspectives motivate task-dependent assistance. For example, an external localization observation can correct a robot's stopping trajectory, but the robot continues moving during transmission and computation. The same observation may therefore have different value at different delivery times.

Ultra-reliable low-latency communication (URLLC)~\cite{popovski,bennis}, finite-blocklength analysis~\cite{polyanskiy}, and short-packet communication~\cite{durisi} provide foundations for timely, reliable delivery. Networked control~\cite{hespanha}, event-triggered scheduling~\cite{tabuada}, rate--cost analysis~\cite{kostina}, value of information~\cite{soleymani}, and age of information~\cite{age} further connect communication to system state and control performance. Thus, state-dependent communication and information timeliness are established ideas. Here, the question is how to allocate a prescribed bidirectional assistance service among locally autonomous robots under a joint task-failure requirement. This requires accounting for local execution, physical evolution while waiting, and fallback after service failure; a common packet-error target alone does not describe these alternatives.

Mobile edge computing (MEC) couples communication resources to computation requirements~\cite{mao,you}, including unmanned aerial vehicle (UAV) trajectory and offloading design for mission completion time~\cite{cao}. Execution uncertainty also affects service reliability~\cite{selfshort,selfuncertain}. Recent robotic communication studies connect transmission decisions more directly to task performance: Diao \emph{et al.}~\cite{diao} combine task-oriented source--channel coding with delay-aware control prediction for autonomous driving, and Chen \emph{et al.}~\cite{chen} use feature and temporal selection for robot-arm reconstruction in a digital twin. Together with selective robotic inference~\cite{adahi}, these studies motivate examining when shared wireless service improves on continued local operation.

Here, the controller and assistance content are prescribed. Conditional failure bounds connect local capability and delay-dependent assistance benefit to multi-robot service allocation under a joint task-risk target. The contribution is this explicit coupling and its tractable consequences, rather than convex energy minimization, device selection, or a Lambert-$W$ expression alone.

We investigate \emph{selective wireless edge for embodied intelligence}: locally autonomous robots share bidirectional wireless links and a reserved edge processor, requesting assistance when needed to meet a task requirement. A conditional risk interface describes local execution, successful assistance, and fallback. Under an explicit batch delivery protocol, we jointly select robots and allocate resources to minimize reserved radio energy.

The analytical results use supplied risk bounds. A simulated one-dimensional stopping task supplies a finite calibration table: external localization supplements onboard perception, and arrival time determines the opportunity for correction. Separate synthetic affine-risk instances examine tighter resource competition. This scope concerns wireless allocation for autonomous robots; it does not establish a general embodied AI framework or validate learned robotic policies.

The main contributions are summarized as follows:
\begin{itemize}
\item \textbf{Task-risk-constrained resource allocation:} Local, assisted, and fallback risks yield a mixed-integer convex radio-energy problem incorporating bidirectional transmission, reserved computation, and response validity.
\item \textbf{Exact benchmarks and performance limits:} For each assistance set, we derive exact feasibility and a unique duration allocation characterized by one multiplier. Constant risks permit inclusion-minimal-set reduction; affine risks induce an effective deadline. Energy floors bound gains from duration allocation and release changes. Exhaustive selection supplies a small-system benchmark.
\item \textbf{Task-based evidence and cost sensitivity:} Independent solvers verify the allocation results. The stopping task, transport-load sensitivities, and synthetic study compare selection, allocation, and release protocols against strong baselines. An extended-cost model optimizes active duration under computation, sensing/processing, and circuit costs. Delay-risk and calibration-shift tests identify limitations of the supplied risk interface.
\end{itemize}

Section~II defines the system; Sections~III--V formulate and solve the allocation problems. Section~VI presents numerical results, and Section~VII concludes.

\section{System Model}
\subsection{Decision Window and Batch Protocol}
\begin{figure*}[t]
\centering
\begin{minipage}[b]{0.6\textwidth}\centering
\includegraphics[width=\linewidth]{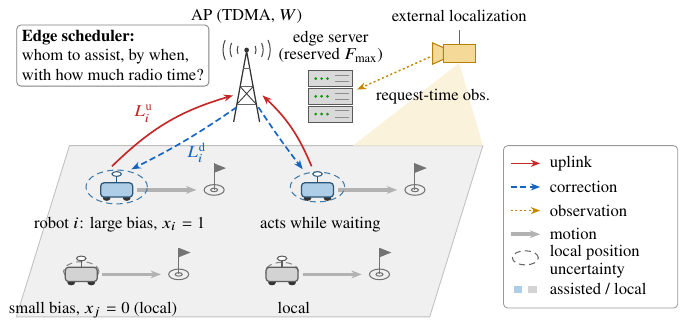}\\[-1pt]{\footnotesize (a)}
\end{minipage}\hfill
\begin{minipage}[b]{0.38\textwidth}\centering
\includegraphics[width=\linewidth]{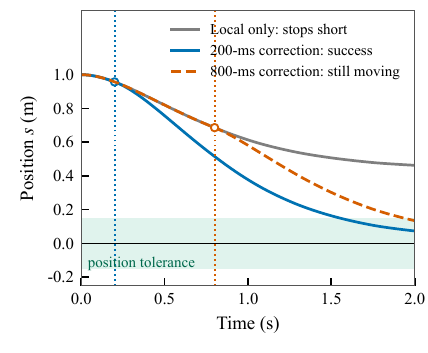}\\[-1pt]{\footnotesize (b)}
\end{minipage}
\caption{(a) Selective wireless edge assistance. Robots with large local position uncertainty ($x_i=1$) upload $L_i^{\rm u}$ bits and receive an $L_i^{\rm d}$-bit correction computed from an external request-time observation; the others act locally ($x_j=0$). All robots keep moving while a request is served. (b) One simulated trajectory of the task in Section~\ref{sec:closedloop} (initial position 1 m, local bias $-0.45$ m, chosen for illustration): without correction the robot stops short; a correction at 200 ms succeeds, whereas the same correction at 800 ms leaves the robot moving faster than 0.2 m/s at 2 s. Failure probabilities are reported in Fig.~\ref{fig:closedloopdelay}.}
\label{fig:system}
\end{figure*}

\begin{figure}[t]
\centering
\includegraphics[width=\columnwidth]{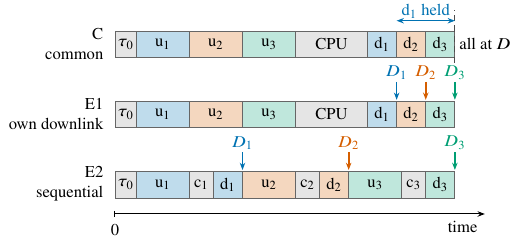}
\caption{Release protocols for three selected robots (schematic, not to scale). C releases every response at $D$ and holds back responses that are ready earlier; E1 releases each at the end of its own downlink; E2 serves robots sequentially and releases each at completion (Section~\ref{sec:release}).}
\label{fig:timeline}
\end{figure}

Consider $N$ robots and one edge server over a service window $H>0$, as illustrated in Fig.~\ref{fig:system}(a). Row C of Fig.~\ref{fig:timeline} shows the batch delivery protocol considered first. Task outcomes are evaluated over a horizon $T_{\rm task}\ge H$, measured from the same initial instant. The scheduler observes an initial state summary $\xi$; all task probabilities are conditional on this information, without knowledge of future task or channel realizations.

For robot $i\in\{1,\ldots,N\}$, let $x_i\in\{0,1\}$ indicate whether it requests edge assistance ($x_i=1$) or executes locally without assistance ($x_i=0$). A selected robot is one scheduled to request assistance, which may still fail. The prescribed service requires an uplink payload of length $L_i^{\rm u}>0$ bits, a downlink payload of length $L_i^{\rm d}>0$ bits, and a reserved workload budget of $C_i>0$ processor cycles. The response deadline is $d_i\in(0,H]$. The robot follows a specified controller while waiting and a specified fallback after service failure.

The protocol consists of overhead $\tau_0$, all time-division multiple-access (TDMA) uplinks, a computation phase of duration $\tau_{\rm c}$, and all TDMA downlinks. Let $t_i^{\rm u}\ge0$ and $t_i^{\rm d}\ge0$ denote robot $i$'s allocated uplink and downlink transmission durations, respectively; both are zero when $x_i=0$. Selected responses are released together at
\begin{equation}
D=\tau_0+\sum_i(t_i^{\rm u}+t_i^{\rm d})+\tau_{\rm c}.\label{eq:D}
\end{equation}
The server reserves $F_{\max}>0$ cycles/s for this batch, with no external queue. CPU sharing or preemptive execution makes computation feasibility equivalent to
\begin{equation}
\sum_i x_iC_i\le F_{\max}\tau_{\rm c}.
\end{equation}
For a nonempty batch and positive $\tau_{\rm c}$, shares $f_i=x_iC_i/\tau_{\rm c}$ construct a feasible allocation. Additional per-job speed limits or nonpreemptive accelerators are not included. Common release is a protocol assumption: it couples the selected services through the earliest deadline and can hold back responses that are ready earlier. Section~\ref{sec:release} compares it with per-robot release.

The overhead $\tau_0$ bounds measurement, signaling, guard, and encoding/decoding time. The baseline objective minimizes reserved uplink and downlink energy; Section~\ref{sec:extendedcost} adds computation, sensing and processing, and active circuit costs. Jobs exceeding quotas are aborted, so reserved energy can exceed actual consumption. An allocation-independent energy offset does not affect the optimizer.

Since local control continues during service, response time determines the remaining opportunity for assistance to affect the task, as Fig.~\ref{fig:system}(b) shows for one trajectory.

\subsection{Task Risk and Service Failures}
Let $\mathcal F_i$ be a precisely specified task-failure event over $[0,T_{\rm task}]$, such as violation of a tracking tolerance or failure to stop within a target region at $T_{\rm task}$. Task failure, service failure, and refusal to admit a service request are distinct events.
\begin{assumption}[Conditional risk interface]\label{ass:risk}
The local policy has task-failure probability at most $p_i^{\rm L}$. For all admissible schedules delivering by $d_i$, the conditional task-failure probabilities given successful service and given failed service with fallback are at most $p_i^{\rm R}$ and $p_i^{\rm F}$, respectively. These bounds hold conditional on $\xi$ and uniformly over schedules selected using $\xi$.
\end{assumption}
These bounds must incorporate physical evolution during waiting. In particular, $p_i^{\rm F}$ need not equal $p_i^{\rm L}$. Dataset-average failure rates alone do not establish this assumption, since selection based on task difficulty can change conditional failure probabilities.

For robot $i$ and directional link $a\in\{{\rm u,d}\}$, where $\mathrm u$ and $\mathrm d$ denote uplink and downlink, let $G_i^a$ be the random channel power gain and $\underline g_i^a>0$ a conservative deterministic gain threshold. Let $\widetilde C_i$ be the random computational workload required by the assistance service and $C_i$ its reserved workload budget. The prescribed probabilities $\delta_i^a,\delta_i^{\rm c}\in[0,1]$ bound link outage and workload-budget exceedance, respectively:
\begin{align}
\Prob(G_i^a<\underline g_i^a\mid\xi)&\le\delta_i^a,\\
\Prob(\widetilde C_i>C_i\mid\xi)&\le\delta_i^{\rm c}.
\end{align}
Under ideal capacity-achieving coding and no additional service-failure mechanisms, the probability of service failure is at most
\begin{equation}
\delta_i=\min\{1,\delta_i^{\rm u}+\delta_i^{\rm d}+\delta_i^{\rm c}\}.
\end{equation}
This follows from a union bound and requires no independence. The bounds must remain valid for the chosen service interval. Residual coding errors require separate accounting; the Shannon model does not establish finite-blocklength reliability.

We use $[z]^+\triangleq\max\{z,0\}$ for the positive part of $z$.
\begin{lemma}[Assisted task-risk bound]\label{lem:risk}
A valid assisted-risk bound is
\begin{equation}
r_i=p_i^{\rm R}+\delta_i[p_i^{\rm F}-p_i^{\rm R}]^+.\label{eq:risk}
\end{equation}
For $p_i^{\rm F}\ge p_i^{\rm R}$, it equals $(1-\delta_i)p_i^{\rm R}+\delta_i p_i^{\rm F}$.
\end{lemma}
\begin{proof}
Let $q_i\in[0,\delta_i]$ be the actual service-failure probability. Conditioning on service outcome bounds task failure by $p_i^{\rm R}+q_i(p_i^{\rm F}-p_i^{\rm R})$. Maximization over this interval gives \eqref{eq:risk}.
\end{proof}
Another union bound gives
\begin{equation}
\Prob\left(\bigcup_i\mathcal F_i\mid\xi\right)
\le\sum_i[(1-x_i)p_i^{\rm L}+x_i r_i].\label{eq:joint}
\end{equation}
Controlling this sum is sufficient, generally not necessary, for joint reliability over the specified task horizon. It is not a repeated-operation stability or mission-level safety result.

\subsection{Wireless Resources}
Let $W>0$ be the link bandwidth, $N_0>0$ the noise power spectral density, and $\gamma_i^a=\underline g_i^a/(N_0W)>0$ the conservative channel gain normalized by noise power. For each robot and directional link, $e_i^a\ge0$ denotes the allocated transmission energy. The payload delivered using duration $t$ and energy $e$ is conservatively modeled as
\begin{equation}
\Phi_i^a(t,e)=Wt\log_2(1+\gamma_i^a e/t).\label{eq:rate}
\end{equation}
The peak-power limit is $0\le e\le P_i^a t$, where $P_i^a>0$. On this domain the closed extension satisfies $\Phi_i^a(0,0)=0$. This is a quasi-static outage model with fixed reliability budgets and conservative channel gains.

\section{Optimization Problem}
Let $\bm x$, $\bm t$, and $\bm e$ collect the selection indicators, transmission durations, and transmission energies, respectively, and let $\varepsilon\in(0,1)$ be the prescribed upper bound on the joint task-failure probability. The joint selection and allocation problem is
\begin{subequations}\label{eq:P1}
\begin{align}
\text{(P1)}\quad \min_{\bm x,\bm t,\bm e,\tau_{\rm c},D}\quad&\sum_{i,a}e_i^a\\
\text{s.t.}\quad&\sum_i[(1-x_i)p_i^{\rm L}+x_i r_i]\le\varepsilon,\label{eq:rc}\\
&x_iL_i^a\le\Phi_i^a(t_i^a,e_i^a),\quad\forall i,a,\\
&\sum_i x_iC_i\le F_{\max}\tau_{\rm c},\\
&D=\tau_0+\sum_{i,a}t_i^a+\tau_{\rm c},\\
&D\le H,\\
&D\le d_i+(H-d_i)(1-x_i),\quad\forall i,\\
&0\le e_i^a\le P_i^a t_i^a,\quad\forall i,a,\\
&0\le t_i^a\le Hx_i,\quad\forall i,a,\\
&0\le\tau_{\rm c}\le H\sum_i x_i,\\
&x_i\in\{0,1\},\quad\forall i .
\end{align}
\end{subequations}
We assume $0\le\tau_0\le H$. Only robots selected for assistance ($x_i=1$) impose response deadlines; unselected robots ($x_i=0$) execute locally and incur no incremental radio energy in this accounting. Selection does not guarantee successful service, whose failure probability is accounted for in $r_i$.

The risk constraint determines whom to assist, while the payload, computation, and timing constraints determine how to deliver that assistance. Fixing $\bm x$ separates these decisions and yields the allocation subproblem below.

\begin{proposition}[Convex structure]
Problem (P1) is mixed-integer convex. Both its fixed-selection subproblem and its relaxation $x_i\in[0,1]$ are convex.
\end{proposition}
\begin{proof}
The perspective of the concave function $\log_2(1+\gamma p)$ is jointly concave in $(t,e)$. Hence $x_iL_i^a-\Phi_i^a(t_i^a,e_i^a)\le0$ is convex. The remaining constraints and objective are affine after relaxing integrality.
\end{proof}
A fractional selection gives a lower bound, not automatically a realizable randomized policy. If $\sum_i p_i^{\rm L}\le\varepsilon$, all-local operation is globally optimal with zero incremental radio energy. Conversely, $\sum_i\min\{p_i^{\rm L},r_i\}\le\varepsilon$ is necessary but insufficient: the required services might not fit their deadlines.

\section{Exact Solution Structure}
\subsection{Fixed-Set Feasibility}
For a nonempty assistance set $\cS$, define
\begin{align}
R(\cS)&=\sum_{i\notin\cS}p_i^{\rm L}+\sum_{i\in\cS}r_i,\\
d_{\cS}&=\min\{H,\min_{i\in\cS}d_i\},\\
c_{\cS}&=\sum_{i\in\cS}C_i/F_{\max},\\
T_{\cS}&=d_{\cS}-\tau_0-c_{\cS}.
\end{align}
Let $\cJ(\cS)$ contain both links of each selected robot, with abbreviated parameters $(L_j,\gamma_j,P_j)$. Their minimum durations are
\begin{equation}
\ell_j=\frac{L_j}{W\log_2(1+\gamma_jP_j)}.
\end{equation}
\begin{theorem}[Exact feasibility]\label{thm:feasible}
A nonempty set is feasible for (P1) if and only if
\begin{equation}
R(\cS)\le\varepsilon,\qquad\sum_{j\in\cJ(\cS)}\ell_j\le T_{\cS}.\label{eq:test}
\end{equation}
\end{theorem}
\begin{proof}
Peak power implies $t_j\ge\ell_j$, while computation requires $\tau_{\rm c}\ge c_{\cS}$. Combining these bounds with $D\le d_{\cS}$ proves necessity. For sufficiency choose $t_j=\ell_j$, $e_j=P_j\ell_j$, and $\tau_{\rm c}=c_{\cS}$, with unselected resources zero. These choices satisfy every service constraint whenever \eqref{eq:test} holds.
\end{proof}

\subsection{Energy-Optimal Duration Allocation}
The least energy needed for positive payload $L_j$ in duration $t_j\ge\ell_j$ is
\begin{equation}
E_j(t_j)=\frac{t_j}{\gamma_j}\big[\exp(a_j/t_j)-1\big],\quad a_j=L_j\ln2/W.\label{eq:E}
\end{equation}
With $z=a_j/t_j>0$,
\begin{align}
E_j'(t_j)&=\frac{\exp(z)(1-z)-1}{\gamma_j}<0,\\
E_j''(t_j)&=\frac{a_j^2\exp(a_j/t_j)}{\gamma_j t_j^3}>0.
\end{align}
The first sign follows since $\exp(z)(1-z)$ decreases from one for positive $z$.
\begin{lemma}[Tight time budget]\label{lem:tight}
For a nonempty feasible set, the energy optimum has $\tau_{\rm c}=c_{\cS}$ and $\sum_jt_j=T_{\cS}$.
\end{lemma}
\begin{proof}
Any computation time exceeding $c_{\cS}$ can be reassigned to a selected link, preserving feasibility and strictly reducing energy. Similarly, any slack before $d_{\cS}$ can enlarge a selected slot. The necessary power decreases with duration, so the peak constraint remains satisfied.
\end{proof}
Thus the fixed-set problem becomes
\begin{equation}
\min_{\{t_j\}}\sum_j E_j(t_j)\quad\text{s.t.}\quad t_j\ge\ell_j,\quad\sum_jt_j=T_{\cS}.\label{eq:fixed}
\end{equation}
\begin{theorem}[Unique optimal allocation]\label{thm:kkt}
If $T_{\cS}=\sum_j\ell_j$, the only duration vector is $t_j=\ell_j$. Otherwise the unique optimum is
\begin{equation}
t_j^\star=\max\left\{\ell_j,\frac{a_j}{1+W_0((\lambda^\star\gamma_j-1)/\mathrm e)}\right\},\label{eq:lambert}
\end{equation}
where $W_0$ is the principal Lambert $W$ branch and $\lambda^\star>0$ uniquely solves $\sum_jt_j^\star=T_{\cS}$.
\end{theorem}
\begin{proof}
Strict convexity ensures uniqueness. When the time budget exceeds the sum of lower bounds, relative strict feasibility ensures the KKT conditions are necessary and sufficient. Stationarity with sum multiplier $\lambda$ and lower-bound multiplier $\mu_j\ge0$ gives $E_j'(t_j)+\lambda-\mu_j=0$. Therefore $-E_j'(t_j)=\lambda$ at an interior link and $-E_j'(\ell_j)\le\lambda$ at a bound link.

Substituting $z=a_j/t_j$ into the interior equation yields $(z-1)\exp(z)=\lambda\gamma_j-1$. Hence $z=1+W_0((\lambda\gamma_j-1)/\mathrm e)$, where the principal branch ensures $z>0$. Clipping at $\ell_j$ gives \eqref{eq:lambert}. As $\lambda$ decreases to zero, the duration sum diverges; as it increases, the sum continuously decreases to $\sum_j\ell_j$. It is strictly decreasing whenever above this minimum, establishing the unique root.
\end{proof}
Bracketing and bisection suffice. Near $v=\lambda\gamma_j=0$, cancellation can be avoided by solving the monotone stationarity equation directly or using $z=\sqrt{2v}-2v/3+O(v^{3/2})$.

\subsection{Low-Rate Energy Bound}
For a fixed nonempty set, define $z_j=a_j/t_j$ and the radio-energy floor
\begin{equation}
E_{\rm floor}(\cS)=\sum_{j\in\cJ(\cS)}\frac{a_j}{\gamma_j},\qquad
a_j=\frac{L_j\ln 2}{W}.
\end{equation}
For any feasible allocation with $z_j\le z_{\max}$,
\begin{equation}
E_{\rm floor}(\cS)\le\sum_j E_j(t_j)
\le E_{\rm floor}(\cS)\frac{\exp(z_{\max})-1}{z_{\max}}.\label{eq:energyfloor}
\end{equation}
To prove \eqref{eq:energyfloor}, write $E_j(t_j)=(a_j/\gamma_j)(\exp(z_j)-1)/z_j$ and use the monotonicity of $(\exp(z)-1)/z$ for $z>0$. Its limit at zero is one, and the upper factor is $1+z_{\max}/2+O(z_{\max}^2)$. Thus, small payloads relative to the available time--bandwidth product leave little room for duration optimization within a given set. This conclusion concerns radio energy under the stated cost model; different sets can still have different energy floors.

\subsection{Selection Structure}
\begin{proposition}[Monotonic service cost]\label{prop:set}
If $\cS_1\subseteq\cS_2$ and $\cS_2$ is service-feasible, then $\cS_1$ is service-feasible and has no greater minimum radio energy. Risk feasibility need not be preserved.
\end{proposition}
\begin{proof}
Delete the removed robots' slots and workloads from a feasible allocation for $\cS_2$. Completion cannot become later and the remaining deadlines cannot become tighter. Energy cannot increase. Optimizing the resulting allocation proves the claim.
\end{proof}
Define $g_i=p_i^{\rm L}-r_i$.
\begin{corollary}[Selection reduction]\label{cor:selection}
If (P1) is feasible, an optimum exists excluding every robot with $g_i\le0$, and among inclusion-minimal risk-feasible subsets of the remaining robots.
\end{corollary}
\begin{proof}
Removing $g_i\le0$ robots does not increase risk or service cost. Starting from any remaining feasible set, repeatedly remove a robot whenever risk feasibility remains. Proposition~\ref{prop:set} preserves service feasibility and prevents any energy increase. The finite procedure ends at an inclusion-minimal risk-feasible set.
\end{proof}
Inclusion-minimal is not minimum-cardinality: several inexpensive services can cost less than one expensive service. Algorithm~\ref{alg:exact} gives an exact benchmark. Its worst-case selection complexity remains exponential, with at most $2^N$ subsets and $O(N)$ link evaluations per scalar root evaluation. Bisection is logarithmic in multiplier accuracy after bracketing.
\begin{algorithm}[t]
\caption{Exact Constant-Risk Benchmark}\label{alg:exact}
\begin{algorithmic}[1]
\If{$\sum_i p_i^{\rm L}\le\varepsilon$}
\State \Return all-local operation and zero radio energy
\EndIf
\State Initialize incumbent energy to $+\infty$
\State Retain robots with $g_i>0$
\For{each inclusion-minimal risk-feasible set $\cS$}
\If{$\sum_{j\in\cJ(\cS)}\ell_j\le T_{\cS}$}
\State Obtain durations from Theorem~\ref{thm:kkt}: $t_j=\ell_j$ if $\sum_j\ell_j=T_{\cS}$; otherwise bisect on $\lambda$ in \eqref{eq:lambert}
\State Compute energy using \eqref{eq:E}
\State Update incumbent if energy decreases
\EndIf
\EndFor
\State \Return incumbent or infeasible
\end{algorithmic}
\end{algorithm}

\subsection{Beyond Radio Transmission Energy}\label{sec:extendedcost}
To examine the cost interpretation, let $\zeta_i\ge0$ be the edge energy per reserved processor cycle, $E_i^{\rm sp}\ge0$ the additional sensing and processing energy per request, and $P_{{\rm cir},j}>0$ the combined incremental active circuit power for link $j$. Define $K_i=\zeta_i C_i+E_i^{\rm sp}$. With fixed service and hardware coefficients, the incremental service energy is
\begin{equation}
E_{\rm inc}=\sum_{j\in\cJ(\cS)}[E_j(t_j)+P_{{\rm cir},j}t_j]+\sum_{i\in\cS}K_i.\label{eq:extendedenergy}
\end{equation}
Coefficients describe a fixed operating point, with incremental link circuitry sleeping outside active slots. A common local sensing/control cost cancels only if independent of selection and timing; dynamic voltage/frequency scaling is not modeled.

For a fixed set and permitted release time $D$, reserve $\tau_{\rm c}=c_{\cS}$ and allow idle slack: $D=\tau_0+c_{\cS}+\sum_jt_j+\tau_{\rm id}$, $\tau_{\rm id}\ge0$. Hence $\sum_jt_j\le T=D-\tau_0-c_{\cS}$, with risk evaluated at the actual release $D$, not an uncalibrated earlier completion.
\begin{proposition}[Allocation with active circuit costs]\label{prop:circuit}
For $T\ge\sum_j\ell_j$, the fixed-set minimizer of \eqref{eq:extendedenergy} is unique. At equality, $t_j^\star=\ell_j$. Otherwise,
\begin{equation}
t_j^\star=\max\!\left\{\ell_j,\frac{a_j}{1+W_0(((P_{{\rm cir},j}+\lambda)\gamma_j-1)/\mathrm e)}\right\},\label{eq:circuitduration}
\end{equation}
where $\lambda\ge0$, $\sum_jt_j^\star\le T$, and
$\lambda(\sum_jt_j^\star-T)=0$.
\end{proposition}
\begin{proof}
Each summand has second derivative $E_j''(t_j)>0$, giving strict convexity on the compact feasible set. Stationarity at an interior slot is $E_j'(t_j)+P_{{\rm cir},j}+\lambda=0$; inversion gives \eqref{eq:circuitduration}, clipped at the peak-power duration. If the durations at $\lambda=0$ fit, they are optimal; otherwise a positive multiplier enforces equality. Constants $K_i$ affect selection but not this fixed-set allocation.
\end{proof}
For tabulated risks, apply this allocation to the sets and release times in Section~\ref{sec:tabulated}. Nonnegative added costs cannot make assistance cheaper than the same all-local controller, which may fail the risk target. If assistance replaces local inference costing $E_i^{\rm rep}$, savings require $E_{\rm inc}<\sum_{i\in\cS}E_i^{\rm rep}$ at comparable task risk. Such replacement costs are not measured here.

\section{Delay-Dependent Task Risk}
Constant task-risk bounds isolate allocation but make longer transmission always beneficial. To account for deterioration while a robot waits, suppose a calibrated uniform envelope is available:
\begin{equation}
\Prob(\mathcal F_i\mid\text{assisted at }D,\xi)\le\alpha_i+\beta_iD,\quad\beta_i\ge0.\label{eq:affine}
\end{equation}
Such an envelope can follow from affine successful-service and fallback bounds under fixed $\delta_i$, provided their ordering holds throughout the relevant interval. Values above one remain conservative but loose. The coefficients are assumed inputs; no empirical curve is fitted here.

Replace \eqref{eq:rc} by
\begin{equation}
\sum_i[(1-x_i)p_i^{\rm L}+\alpha_ix_i+\beta_iw_i]\le\varepsilon,\label{eq:newrisk}
\end{equation}
where $w_i=x_iD$.
\begin{proposition}[Exact binary-product reformulation]
For binary $x_i$ and $0\le D\le H$, the constraints
\begin{align}
0\le w_i&\le Hx_i,\qquad w_i\le D,\\
w_i&\ge D-H(1-x_i)
\end{align}
are equivalent to $w_i=x_iD$. The extended problem is mixed-integer convex.
\end{proposition}
\begin{proof}
For $x_i=0$ the first bounds force $w_i=0$, and the last holds because $D\le H$. For $x_i=1$, the last two inequalities force $w_i=D$. Every added constraint is affine.
\end{proof}
For a fixed set, define
\begin{equation}
A_{\cS}=\sum_{i\notin\cS}p_i^{\rm L}+\sum_{i\in\cS}\alpha_i,\quad B_{\cS}=\sum_{i\in\cS}\beta_i .
\end{equation}
\begin{theorem}[Risk-induced deadline]\label{thm:delay}
If $B_{\cS}>0$, define
\begin{equation}
\widehat d_{\cS}=\min\left\{d_{\cS},\frac{\varepsilon-A_{\cS}}{B_{\cS}}\right\}.
\end{equation}
The set is feasible exactly when
\begin{equation}
\sum_{j\in\cJ(\cS)}\ell_j\le\widehat d_{\cS}-\tau_0-c_{\cS}.
\end{equation}
Theorem~\ref{thm:kkt} applies with this reduced time budget. If $B_{\cS}=0$, require $A_{\cS}\le\varepsilon$ and use the original deadline.
\end{theorem}
\begin{proof}
For a fixed set, \eqref{eq:newrisk} is exactly $A_{\cS}+B_{\cS}D\le\varepsilon$. Positive slope gives the additional deadline. The necessity and constructive sufficiency in Theorem~\ref{thm:feasible} then apply unchanged. Strictly decreasing link energy makes the reduced time budget tight, so the optimality proof also carries over. Zero slope yields a duration-independent risk test.
\end{proof}
Task deterioration therefore tightens the transmission deadline. Since risk reduction now depends on $D$, the inclusion-minimal-set reduction in Corollary~\ref{cor:selection} need not hold. Exhaustive selection with the new feasibility test remains exact.

For a fixed set with $B_{\cS}>0$, the dimensionless ratio
\begin{equation}
\rho_{\cS}=\frac{\tau_0+c_{\cS}+\sum_{j\in\cJ(\cS)}\ell_j}{\widehat d_{\cS}}\label{eq:load}
\end{equation}
summarizes service load for $\widehat d_{\cS}>0$. Values above one rule out the set; equality requires every link to use peak power. Below one, timing slack can reduce radio energy, subject to the task-induced deadline.

\subsection{Allocation with Tabulated Task Risks}\label{sec:tabulated}
The task interface need not be affine. Suppose local bounds $\bar p_i^{\rm L}$ and assisted bounds $\bar r_i(D_q)$ are available only at specified delivery times $\mathcal D=\{D_1,\ldots,D_Q\}\subset(0,H]$. Define
\begin{equation}
\bar R(\cS,D_q)=\sum_{i\notin\cS}\bar p_i^{\rm L}+\sum_{i\in\cS}\bar r_i(D_q).
\end{equation}
For each nonempty set and delivery time, let $E^\star(\cS,D_q)$ be the optimum of \eqref{eq:fixed} with time budget $D_q-\tau_0-c_{\cS}$. An exact benchmark on this grid is
\begin{equation}
\min_{\substack{\varnothing\ne\cS\subseteq\{1,\ldots,N\},\ D_q\in\mathcal D}}
E^\star(\cS,D_q)\label{eq:grid}
\end{equation}
subject to $\bar R(\cS,D_q)\le\varepsilon$, $D_q\le d_{\cS}$, and $\sum_j\ell_j\le D_q-\tau_0-c_{\cS}$. All-local execution is also a candidate whenever $\sum_i\bar p_i^{\rm L}\le\varepsilon$. Responses are released at the selected $D_q$, so evaluating its calibrated risk is consistent with the protocol. Enumerating the candidates and applying Theorem~\ref{thm:kkt} solves this finite problem exactly, with at most $Q(2^N-1)$ fixed-set solves. This establishes neither optimality over uncalibrated delivery times nor the validity of interpolation between them.

\subsection{Risk Estimation Beyond a Finite Table}\label{sec:risklearning}
A learned predictor or world model could estimate local, successful-assistance, and fallback risks from observable state $\xi$, policy, and response delay $D$. For mode $m\in\{\mathrm L,\mathrm R,\mathrm F\}$, a possible interface is
\begin{equation}
\bar p_i^m(\xi,D)=\min\{1,\widehat p_i^m(\xi,D)+b_i^m(\xi,D)\},\label{eq:predictiveinterface}
\end{equation}
where $\widehat p_i^m\in[0,1]$ is a prediction and $b_i^m\ge0$ must bound underestimation simultaneously over all scheduler-admissible inputs. The local mode may omit $D$. Average prediction accuracy does not establish this continuous-state coverage.

A conservative route freezes the predictor and policy, calibrates finite classes and delivery times on independent trajectories, and restricts scheduling to that family. Updates require fresh validation and confidence budgets summing to the overall error allowance. Selected-request logs lack outcomes of unchosen modes; distribution shifts require recalibration or a separately validated policy, not an automatic all-local safety claim. This is a future implementation route: the present task uses a finite table, and \eqref{eq:affine} remains an assumed envelope.

\subsection{Common Versus Per-Robot Release}\label{sec:release}
Common release couples every selected service to the last completion. Consider two alternatives with the same overhead, radio time, and reserved CPU, illustrated in rows E1 and E2 of Fig.~\ref{fig:timeline}. For a set $\cS$ served in order $\pi=(\pi_1,\ldots,\pi_n)$, protocol E1 retains the batch phases but lets robot $\pi_m$ use its response at the end of its own downlink slot:
\begin{equation}
D_m^{\rm E1}=\tau_0+\sum_{k=1}^{n}t_{\pi_k}^{\rm u}+c_{\cS}+\sum_{k\le m}t_{\pi_k}^{\rm d}.
\end{equation}
Protocol E2 serves robots sequentially through uplink, computation at rate $F_{\max}$, and downlink, and releases each response at completion:
\begin{equation}
D_m^{\rm E2}=\tau_0+(m-1)\tau_{\rm s}+\sum_{k\le m}\Big(t_{\pi_k}^{\rm u}+\frac{C_{\pi_k}}{F_{\max}}+t_{\pi_k}^{\rm d}\Big),\label{eq:e2}
\end{equation}
where $\tau_{\rm s}\ge0$ is an optional switching overhead. Applying \eqref{eq:affine} at each robot's own arrival time, a set and order are feasible when $D_m\le\min\{H,d_{\pi_m}\}$ for all $m$ and $A_{\cS}+\sum_m\beta_{\pi_m}D_m\le\varepsilon$. Denote the common-release protocol of (P1) by C.
\begin{proposition}[Release ordering]\label{prop:release}
For a fixed set, order, and durations with $\tau_{\rm s}=0$, $D_m^{\rm E2}\le D_m^{\rm E1}\le D$ for every $m$. Hence the minimum radio energies satisfy $E^{\rm E2}\le E^{\rm E1}\le E^{\rm C}$, and every set admitted under C is admitted under E1 and E2.
\end{proposition}
\begin{proof}
Partial sums of nonnegative uplink durations and workloads are bounded by their totals, giving the first inequality; the same argument for downlinks gives the second. Since $\beta_i\ge0$, the deadline and risk constraints are monotone in completion times. A schedule feasible under C therefore remains feasible under E1 and E2 with the same energy.
\end{proof}
For a fixed set and order, every constraint is linear in the durations with nonnegative coefficients, so feasibility is decided at $t_j=\ell_j$ and the allocation remains a convex program. Unlike Theorem~\ref{thm:kkt}, nested deadlines can activate several multipliers, and order selection adds up to $n!$ candidates per set.

\begin{proposition}[Protocol-independent energy floor]\label{prop:floor}
Let $\mathcal M=\{i:p_i^{\rm L}>\varepsilon\}$, with $\bar p_i^{\rm L}$ in place of $p_i^{\rm L}$ for tabulated bounds. Under any release protocol that uses the rate model \eqref{eq:rate} and the joint risk sum, every feasible assistance set contains $\mathcal M$ and requires radio energy at least $E_{\rm floor}(\mathcal M)$.
\end{proposition}
\begin{proof}
All risk terms are nonnegative, so leaving any $i\in\mathcal M$ unassisted violates the risk constraint. For every duration, $E_j(t_j)\ge a_j/\gamma_j$ by \eqref{eq:energyfloor}, and the floor is nondecreasing in the set.
\end{proof}

\section{Numerical Results}\label{sec:numerics}
The experiments use two risk models. The closed-loop task supplies the tabulated risks of Section~\ref{sec:tabulated}; it neither fits nor validates the affine envelope \eqref{eq:affine}. Additional transport-load and cost sensitivities retain that same table. The separate synthetic study supplies assumed affine risks to examine resource competition. None of these studies is a hardware or deployment measurement.

\subsection{Closed-Loop Task and Communication Demand}\label{sec:closedloop}
We first connect the scheduler to a simulated task rather than assigning risk coefficients directly. This preliminary study considers one-dimensional motion to a stopping goal; it does not model hardware, image processing, or a learned robot policy. With a 20-ms control interval, the position and velocity evolve as
\begin{align}
s_{k+1}&=s_k+\Delta t\,v_k+\tfrac12\Delta t^2(u_k+w_k),\\
v_{k+1}&=v_k+\Delta t(u_k+w_k),
\end{align}
where $w_k$ is independent Gaussian acceleration noise with standard deviation $0.15$ m/s$^2$. The fixed controller is $u_k=\operatorname{clip}(-5\hat s_k-4v_k,-3,3)$, with velocity assumed directly available. Local position measurements contain a trajectory-constant Gaussian bias and independent measurement noise of standard deviation 0.01 m. Six task classes combine initial positions $\{0.4,1\}$ m with bias standard deviations $\{0.05,0.15,0.30\}$ m. Failure means $|s|>0.15$ m or $|v|>0.2$ m/s at the end of a two-second episode; no path-safety claim is made.

Write the local observation as $y_k=s_k+b+n_k$ and the external request-time observation as $z_0=s_0+\nu$, where $b$ is the bias and $\nu$ has standard deviation 0.02 m. The edge returns $\hat b=y_0-z_0$. After successful delivery at $D$, the controller uses $\hat s_k=y_k-\hat b$ for $k\Delta t\ge D$; while waiting and after service failure it uses $\hat s_k=y_k$. The correction therefore contains no future state information. This isolates the value of additional information; camera sensing, vision processing, and infrastructure backhaul remain outside the modeled cost.

\begin{figure}[t]
\centering
\includegraphics[width=\columnwidth]{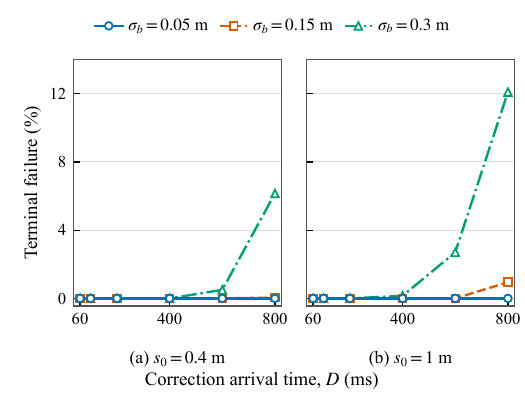}
\caption{Held-out terminal failure under successful assistance, separated by initial position $s_0$; $\sigma_b$ is the bias standard deviation. Each marker uses 2,000 trajectories, including overlapping zeros. Connecting lines do not imply calibrated intermediate risks.}
\label{fig:closedloopdelay}
\end{figure}

For each class, 1,000 calibration trajectories and 2,000 independent test trajectories evaluate local execution and successful correction at six arrival times: 60, 100, 200, 400, 600, and 800 ms. Different policies share the same exogenous disturbances within each split. Fig.~\ref{fig:closedloopdelay} shows the held-out failure fractions. For initial position 1 m and bias standard deviation 0.30 m, local execution fails in 62.2\% of test episodes, whereas successful corrections at 400, 600, and 800 ms yield 0.15\%, 2.7\%, and 12.1\%, respectively. The observed relationship is not forced to be affine.

For class $z$ and policy $q$, let $k_{zq}$ be the number of failures in $n=1000$ independent calibration trajectories. Policies comprise local execution and successful assistance at each of the six times. With $M=6(6+1)=42$ and $\eta=0.05$, the one-sided Clopper--Pearson upper bound is
\begin{equation}
U_{zq}=\begin{cases}
F^{-1}_{\mathrm{Beta}(k_{zq}+1,n-k_{zq})}(1-\eta/M),&k_{zq}<n,\\
1,&k_{zq}=n.
\end{cases}\label{eq:calibration}
\end{equation}
The same trajectories can be reused across policies; independence is required across trajectories within each class-policy pair, not across all 42 estimates. A separate service failure with known probability $\delta=0.02$, independent of task disturbances, causes local fallback. The inputs to \eqref{eq:grid} are therefore
\begin{equation}
\bar p_i^{\rm L}=U_{z_i,0},\qquad
\bar r_i(D_q)=(1-\delta)U_{z_i,q}+\delta U_{z_i,0}.
\end{equation}
\begin{proposition}[Finite-family calibration and selection]\label{prop:calibration}
Assume that future task trajectories follow their calibration class distributions, and that the scheduler uses only the class labels, calibration data, and channel information independent of within-class task disturbances. With probability at least $1-\eta$ over calibration data, every schedule admitted by \eqref{eq:grid} has joint task-failure probability at most $\varepsilon$ under the specified service-failure model.
\end{proposition}
\begin{proof}
Each bound in \eqref{eq:calibration} fails with probability at most $\eta/M$. A union bound gives simultaneous coverage of all class-policy risks with probability at least $1-\eta$. On that event, mixing successful assistance with local fallback gives the stated assisted bounds. A second union bound across robots gives joint risk at most $\bar R(\cS,D_q)$. Simultaneous coverage permits selection using the calibrated bounds. The assumed information restriction preserves each class distribution after that selection.
\end{proof}
This is a statement about task probabilities under a fixed finite family; it does not guarantee that every finite test batch has empirical failure fraction below $\varepsilon$, or establish coverage conditional on arbitrary continuous states. No affine fit or interpolation is used.

We generate 60 five-robot communication scenarios with the parameters in Table~\ref{tab:closedloopparam}. The workload of 20,000 cycles per correction is an accounting assumption for an already available localization estimate, not a measured vision cost. Each selected schedule is then evaluated on 300 fresh joint task episodes, paired across methods.
\begin{table}[t]
\caption{Closed-Loop Study: Task and Service Parameters}\label{tab:closedloopparam}
\centering\footnotesize
\begin{tabular}{@{}ll@{}}
\toprule Parameter & Value or specification\\ \midrule
Task / service horizon & $2$ s / $0.8$ s\\
Control interval & $20$ ms\\
Initial position / bias std. & $\{0.4,1\}$ m / $\{0.05,0.15,0.30\}$ m\\
Failure tolerances & $0.15$ m position, $0.2$ m/s velocity\\
Calibration / test per class & $1000$ / $2000$ trajectories\\
Simultaneous confidence & $95\%$ over $42$ class-policy pairs\\
$N,W,\tau_0$ & $5$, $1$ MHz, $2$ ms\\
$L_i^{\rm u},L_i^{\rm d}$ & $32$ bytes each (application payload)\\
$\gamma_i^{\rm u},\gamma_i^{\rm d}$ & $\mathcal U[2,15]$, $\mathcal U[4,20]$ ${\rm W}^{-1}$\\
$P_i^{\rm u},P_i^{\rm d}$ & $0.3$ W, $1$ W\\
$C_i,F_{\max}$ & $20000$ cycles, $2$ Gcycles/s\\
$\delta,\varepsilon$ & $0.02$, $0.30$\\
Communication / joint tests & $60$ scenarios / $300$ episodes each\\ \bottomrule
\end{tabular}
\end{table}

The exact scheduler, local search initialized by the uncertainty prefix, and the best uncertainty prefix coincide in all 60 scenarios, with mean radio energy $0.15518$ mJ and held-out joint failure fraction $10.289\%$. All-local execution has failure fraction $85.639\%$ on the same scenarios. The next comparison separates the benefit of assistance from that of resource optimization.

\subsection{Separating Assistance Selection from Duration Allocation}\label{sec:attribution}
On the same 60 scenarios, we combine exact or uncertainty-prefix selection with optimal or equal directional durations. Each combination searches its permitted sets and calibrated arrival times for the minimum-energy feasible solution. Equal durations divide the available transmission time after reserving overhead and computation. All methods use the same calibration and channel information.

\begin{table}[t]
\caption{Paired Selection and Allocation Comparison}\label{tab:attribution}
\centering\footnotesize
\begin{tabular}{@{}llrr@{}}
\toprule Selection & Durations & Energy (mJ) & Admit/60\\ \midrule
Exact & Optimal & 0.155184 & 60\\
Uncertainty prefix & Optimal & 0.155184 & 60\\
Exact & Equal & 0.155196 & 60\\
Uncertainty prefix & Equal & 0.155196 & 60\\ \bottomrule
\end{tabular}
\end{table}

Table~\ref{tab:attribution} shows a mean paired saving $100(1-E_{\rm opt}/E_{\rm equal})$ of only $0.00598\%$, with a 95\% scenario-bootstrap interval of $[0.00495,0.00715]\%$. All four combinations select identical sets and arrival times. On 1,000 new joint episodes per scenario, they attain a failure fraction of 10.622\%, with interval $[9.693,11.540]\%$. This test is independent of the earlier 300-episode batch. Both intervals use 2,000 resamples of complete paired scenarios.

Two properties explain this agreement. First, nonnegative terms in the risk sum imply that $\bar p_i^{\rm L}>\varepsilon$ forces $x_i=1$. The 0.15-m and 0.30-m bias classes have local bounds $0.3457$--$0.6585$, exceeding $\varepsilon=0.30$; the 0.05-m classes have bounds below $0.018$. Enumeration confirms that these mandatory members form the optimum in all 60 scenarios. This is a property of the conservative admission constraint, rather than a necessity result for physical success.

Second, the minimum service load divided by the selected arrival time is only $0.00281$--$0.00582$. Equal durations give $z_{\max}\le0.002968$ and energy at most $0.149\%$ above the fixed-set floor in \eqref{eq:energyfloor}. The task improvement therefore comes primarily from timely external information, with little additional benefit from resource optimization in this regime.

\subsection{Transport Load and Extended Service Costs}\label{sec:extendednum}
We retain the 60 scenarios, six calibrated delivery times, 32-byte downlink, and 20,000-cycle workload, and vary only the assumed uplink payload over $32$, $512$, $4096$, $16384$, and $32768$ bytes. All methods reselect their sets and delivery times. At 4096 bytes, all admit 60 scenarios and equal durations incur $6.65\%$ mean paired excess radio energy. At 16384 and 32768 bytes, optimized/equal durations admit $60/27$ and $41/8$ scenarios, respectively. The uncertainty prefix still matches exact selection. The unchanged observation quality makes this a transport-load diagnostic, not evidence of realistic visual-task or selection gains.

For extended energy, we return to 32-byte payloads and assume $\zeta_i=1$ nJ/cycle, $E_i^{\rm sp}=0.1$ mJ/request, and $P_{\rm cir}\in\{0,1,5,20\}$ mW. These are sensitivity coefficients, not measurements. All methods share the costs, risk table, and release grid. The strong equal-slot baseline enumerates all sets and release times and optimizes its common active duration over $\max_j\ell_j\le t\le T/|\cJ(\cS)|$. Thus, it can leave idle slack. Equal-energy ties use the earliest calibrated release time.

\begin{figure*}[t]
\centering
\includegraphics[width=\textwidth]{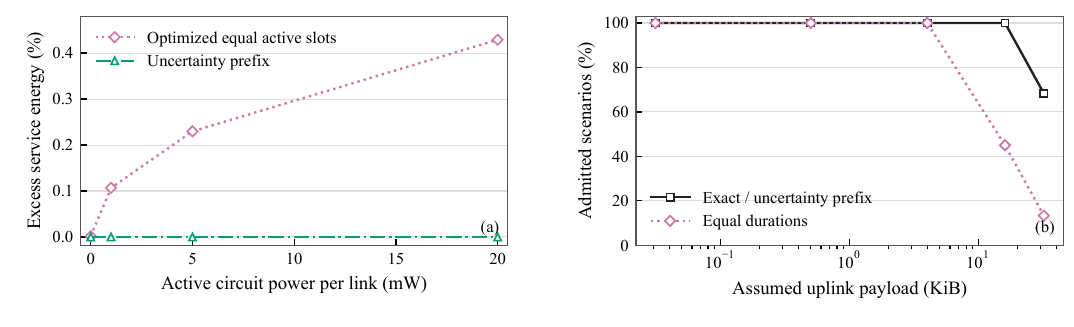}
\caption{Same 60 calibrated task scenarios. (a) Mean paired excess incremental service energy over exact optimization; equal slots also optimize active duration, and the uncertainty prefix matches exact selection. (b) Admission with the radio objective under assumed uplink loads; observation quality and workload stay fixed. All scenarios remain in the admission denominator. Lines connect evaluated points without smoothing.}
\label{fig:extendedcost}
\end{figure*}

At 5 mW, mean incremental energy is $0.61292$ mJ: $0.17600$ radio, $0.02292$ circuit, $0.06900$ computation, and $0.34500$ sensing/processing. Optimized equal slots use $0.61437$ mJ, only $0.230\%$ mean paired excess; the prefix again matches exact selection. All 60 scenarios are admitted at each circuit-power value. Fig.~\ref{fig:extendedcost}(a) shows that the equal-slot excess remains below $0.43\%$. The radio-only design instead costs $3.95901$ mJ at 5 mW because its mean active time is $677.97$ ms, versus $4.58$ ms after reoptimization. This diagnoses a mismatched objective, not superiority over the strong baseline.

\subsection{Sensitivity to Localization Calibration}\label{sec:mismatch}
We freeze the nominal schedules and calibration, then increase only the external localization error standard deviation from 0.02 to 0.10 m. The 1,000-episode attribution-test trajectories are reused with paired normalized noise and service-failure masks across error levels. The scheduler is unaware of the shift.

\begin{figure}[t]
\centering
\includegraphics[width=\columnwidth]{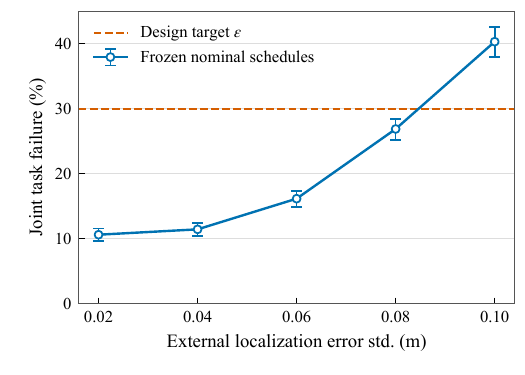}
\caption{Joint task-failure fraction when the external localization error changes but nominal schedules and calibration remain fixed. Error bars are 95\% percentile intervals from resampling the 60 scenarios; they are not simultaneous risk certificates.}
\label{fig:mismatch}
\end{figure}
Fig.~\ref{fig:mismatch} shows an increase from 10.622\% to 40.318\%. At 0.08 m, the average failure fraction is 26.890\%, below the target, yet 17 of 60 scenarios have empirical failure fractions above 30\%. At 0.10 m this count becomes 53 of 60, and the mean's scenario-bootstrap interval is $[37.931,42.612]\%$. These counts concern finite test batches; they are not exact counts of violations of the unknown task probabilities. An aggregate average can therefore conceal unfavorable individual scenarios.

This loss of reliability follows from violating the unchanged-distribution premise of Proposition~\ref{prop:calibration}. Assistance quality must remain consistent with calibration or the risk interface must be updated. Reoptimizing radio resources with the same outdated bounds does not restore the guarantee.

\begin{table}[t]
\caption{Synthetic Five-Robot Parameters}\label{tab:param}
\centering\footnotesize
\begin{tabular}{@{}ll@{}}
\toprule Parameter & Value or range\\ \midrule
$N,W$ & $5$, $1$ MHz\\
$H,\tau_0$ & $50$ ms, $1$ ms\\
$d_i$ & $[20,50]$ ms\\
$L_i^{\rm u},L_i^{\rm d}$ & $[1,6]$, $[0.1,0.5]$ kbit\\
$C_i$ & $[1,7]\times10^6$ cycles\\
$F_{\max}$ & $[1.2,3]\times10^9$ cycles/s\\
$\gamma_i^{\rm u},\gamma_i^{\rm d}$ & $[2,15]$, $[4,20]$ ${\rm W}^{-1}$\\
$P_i^{\rm u},P_i^{\rm d}$ & $0.3$ W, $1$ W\\
$p_i^{\rm L},p_i^{\rm R}$ & $[0.035,0.17]$, $[0.004,0.02]$\\
$p_i^{\rm F},\delta_i$ & $p_i^{\rm L}$, $0.02$\\ \bottomrule
\end{tabular}
\end{table}

\subsection{Resource Competition With Strong Baselines}\label{sec:synthetic}
The task study operates in a weak-contention regime. To examine when selection and allocation become consequential, we use 100 synthetic five-robot realizations (seed 20260931) with the ranges in Table~\ref{tab:param}. Kilobit uplink payloads, megacycle workloads, and 20--50 ms deadlines make transmission time scarce relative to the task study. Unless varied, $F_{\max}=2$ Gcycles/s and $\beta_i\sim\mathcal U[0.0001,0.0005]$ per ms. Let $\alpha_i=p_i^{\rm R}+0.02(p_i^{\rm L}-p_i^{\rm R})$ and
\begin{equation}
\varepsilon(q)=\sum_i p_i^{\rm L}-q\sum_i(p_i^{\rm L}-\alpha_i).
\label{eq:riskfraction}
\end{equation}
Here $q$ specifies the required reduction relative to the local-risk sum, normalized by the available zero-delay risk reduction. It is not a task-success probability. A larger $q$ imposes a stricter requirement. The same underlying realizations are retained for all methods and all points within each sweep, yielding 1,400 scenario points in total.

Six schemes share the same affine-risk, deadline, computation, and peak-power constraints, and the same information. Exact selection enumerates all sets with optimal durations. The best channel and best task prefixes order robots by uplink gain and by $p_i^{\rm L}-\alpha_i$, respectively, evaluate every prefix with optimal durations, and keep the feasible prefix of minimum energy. Local search starts from the better of these two solutions, examines single-robot additions/deletions and one-for-one exchanges, and moves to the best feasible neighbor until no improvement larger than $10^{-9}$ mJ remains. If no prefix is feasible, local search reports failure; it is never initialized with the exhaustive optimum. As an allocation ablation, exact selection with equal directional durations enumerates all sets but divides the available transmission time equally. All-assisted serves all five robots with optimal durations.

We report admission over all 100 realizations and the paired excess energy $100(E_{\rm base}/E_{\rm opt}-1)$, averaged over the realizations admitted by each baseline. Exact selection admits every realization admitted by any baseline, so each excess is well defined; the admission panels give its denominators. Lines connect evaluated points without smoothing. These are descriptive synthetic results rather than deployment-performance estimates.

\begin{figure*}[t]
\centering
\includegraphics[width=\textwidth]{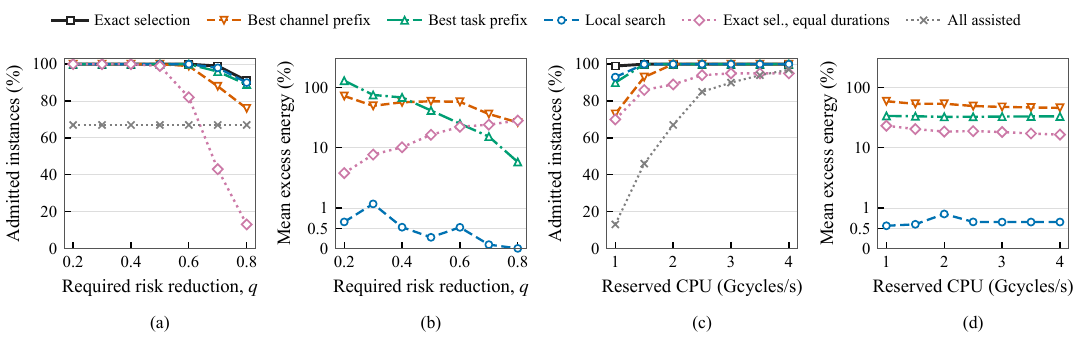}
\caption{Synthetic resource competition over the same 100 realizations. (a), (b): risk requirement $q$ at $F_{\max}=2$ Gcycles/s. (c), (d): reserved CPU capacity at $q=0.55$. Admission counts model constraints, not robot task success; all 100 realizations remain in its denominator. Excess energy is relative to exact selection and averaged over the realizations each baseline admits; the vertical axis is linear below 1\% and logarithmic above. All-assisted excess is reported in the text.}
\label{fig:sweep}
\end{figure*}

\subsubsection{Selection under tightening risk requirements}
Fig.~\ref{fig:sweep}(a) shows that all selection rules admit every realization up to $q=0.5$. At $q=0.8$, exact selection, local search, best task prefix, and best channel prefix admit 91\%, 90\%, 89\%, and 76\%, respectively. Over the admitted realizations, the mean exact energy rises from 0.232 to 1.982 mJ as $q$ increases from 0.2 to 0.8, because a stricter target requires more assistance or earlier delivery. Fig.~\ref{fig:sweep}(b) shows that ordering alone leaves substantial energy: the best channel prefix remains 26--72\% above exact selection. The best task prefix improves from 130\% to 5.8\% as $q$ increases, consistent with stricter targets requiring the high-benefit robots that its ordering ranks first. Local search remains within a mean excess of 1.2\% at every point.

All-assisted admission remains at 67\% throughout, limited by its workload and common deadline rather than by risk. Where admitted, it uses 56--1495\% more energy than exact selection. Assisting more robots therefore does not improve service feasibility.

\subsubsection{When duration allocation matters}
Equal durations behave differently from the task study. Their admission falls from 100\% to 13\% as $q$ increases, because equal shares can violate peak-power limits that unequal shares satisfy. Their mean excess over admitted realizations grows from 3.8\% to 28.3\%. The low-rate bound \eqref{eq:energyfloor} explains the contrast with Table~\ref{tab:attribution}. Under equal durations of the exact sets, the median $z_{\max}$ grows from 0.12 at $q=0.2$ to 1.80 at $q=0.8$, as task-induced deadlines shorten the transmission budget. In the task study, $z_{\max}\le0.003$. The same bound thus separates a regime in which duration optimization is negligible from one in which it changes both energy and admission.

\subsubsection{Effect of edge computing capacity}
In Fig.~\ref{fig:sweep}(c), increasing $F_{\max}$ from 1 to 4 Gcycles/s raises the admission of exact selection from 99\% to 100\%, local search from 93\% to 100\%, best channel prefix from 73\% to 100\%, best task prefix from 90\% to 100\%, equal durations from 70\% to 95\%, and all-assisted from 13\% to 97\%. A smaller computation duration $c_{\cS}$ leaves more time for transmission, which mainly benefits schemes that serve large workloads. The mean exact energy decreases only from 1.036 to 0.901 mJ, since selective assistance already avoids costly workloads. Fig.~\ref{fig:sweep}(d) shows nearly constant excesses: about 46--59\% for the best channel prefix, 33\% for the best task prefix, 17--23\% for equal durations, and below 0.9\% for local search. Server energy is excluded throughout.

\subsubsection{Nominal point}
At $F_{\max}=2$ Gcycles/s and $q=0.55$, exact selection, both prefixes, and local search admit all 100 instances. The channel and task prefixes have mean excesses of $53.765\%$ and $32.604\%$. Local search is optimal in 94 instances, with mean excess $0.855\%$, maximum $22.160\%$, and 95\% percentile-bootstrap interval $[0.197,1.643]\%$ for the mean (2,000 paired-instance resamples, seed 20261001). It queries 18.89 distinct subsets on average versus 32 for enumeration; this does not establish runtime scalability. Its admission falls below exact selection under tighter resources, as Fig.~\ref{fig:sweep} shows, so a small mean energy gap does not imply equal admission capability.

\subsection{Effect of Omitting Delay Risk}\label{sec:delayablation}
\begin{table}[t]
\caption{Delay-Risk Ablation on 24 Synthetic Instances}\label{tab:delay}
\centering\footnotesize
\begin{tabular}{@{}lr@{}}
\toprule Method & Risk-feasible cases\\ \midrule
Joint design with delay risk & 24/24\\
Zero-slope design, actual-risk test & 10/24\\
Zero-slope set, reoptimized resources & 19/24\\ \bottomrule
\end{tabular}
\end{table}
Theorem~\ref{thm:delay} predicts that ignoring task deterioration overstates the usable transmission time. Table~\ref{tab:delay} tests this on the 24 affine-risk solver-check instances, evaluating all allocations against the same affine risk constraint. Optimizing with zero slope and then evaluating the actual risk violates the bound in 14 cases. Retaining that selection and reoptimizing resources with the effective deadline repairs nine. Joint optimization remains feasible in all cases and changes the zero-slope selection in six. Delay awareness therefore matters for both allocation and selection. These are constraint violations under supplied risk bounds, not observed robot failures.

\subsection{Common Versus Per-Robot Release}\label{sec:releasenum}
\emph{Task study.} In all 60 closed-loop scenarios, the exact set equals the forced set $\mathcal M$. Proposition~\ref{prop:floor} then bounds the energy saving of any release protocol, relative to common release, by $0.146\%$ (mean $0.088\%$). This bound needs no task risk at uncalibrated arrival times.

\emph{Synthetic study.} On the same 100 realizations and all 14 sweep points, we enumerate every set and every service order under E1 and E2, solving each fixed-order allocation numerically. Re-solving common release with the same solver reproduces the analytic optimum within relative error $10^{-6}$ on every instance. For 219 randomly sampled fixed-order problems (seed 20261029), independent CVXPY solves agree within relative error $6.4\times10^{-8}$, and every instance satisfies Proposition~\ref{prop:release}. To attribute the gain of E2, two variants retain only part of it: per-robot deadlines with risk evaluated at the last completion, and per-robot risk with deadlines evaluated at the last completion.
\begin{figure}[t]
\centering
\includegraphics[width=\columnwidth]{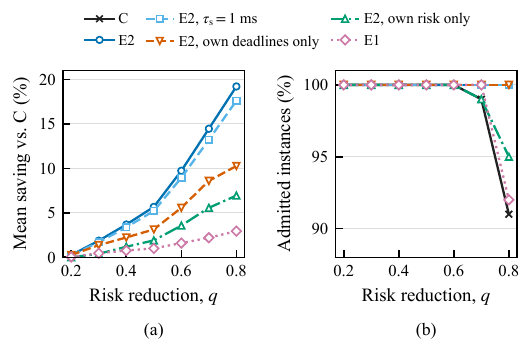}
\caption{Common (C) versus per-robot release, 100 synthetic realizations, $F_{\max}=2$ Gcycles/s. (a) Mean paired saving relative to C. (b) Admission over all realizations.}
\label{fig:release}
\end{figure}

Fig.~\ref{fig:release}(a) shows that the mean saving of E2 grows from 0.26\% at $q=0.2$ to 19.2\% at $q=0.8$, where E2 admits all 100 realizations versus 91 under C. E1 saves at most 2.95\% at any of the 14 points, since downlink payloads are small. A switching overhead $\tau_{\rm s}=1$ ms reduces the E2 saving at $q=0.8$ to 17.6\%. At this point, per-robot deadlines alone save 10.3\% and restore full admission. Per-robot risk alone saves 6.9\% and admits 95 realizations. The effects interact, and the second is specific to task deterioration during service: an early response lowers that robot's risk contribution. Along the CPU sweep at $q=0.55$, the E2 saving decreases from 12.4\% at 1 Gcycles/s to 6.9\% at 4 Gcycles/s. At $q=0.55$ with $F_{\max}\in\{1,2\}$ Gcycles/s and at $q=0.8$, E2 changes the selected set in 15--20 of 100 realizations.

In this regime, release structure matters more than the choice between local search and exact selection. These gains rely on the affine envelope holding at every arrival time and on the synthetic deadline spread; the order search grows factorially, and no scalable ordering rule is proposed here.

\section{Conclusion}
This paper studied task-risk-aware wireless assistance for autonomous robots, motivated by embodied applications. Conditional risk bounds connect local capability, response time, and shared resources, yielding exact batch feasibility and allocation results. A one-dimensional stopping task demonstrates the value of timely information but provides little selection or duration-optimization gain over strong simple rules. Adding computation, sensing/processing, and circuit costs changes the preferred active time, yet properly optimized equal slots remain competitive. Transport-load sensitivity links larger payloads to contention under the same task-risk table; its loads are assumed, not generated by a visual pipeline. Separate synthetic affine-risk instances demonstrate stronger allocation and release-protocol effects. The principal remaining validation is a representative robotic application whose measured payloads, workloads, and deadlines naturally create that competition. Continuous-state risk calibration, learned perception or policies, and energy measurements are also needed before general embodied-AI or system-level efficiency claims can be made.

\end{document}